\PassOptionsToClass{balance=false}{acmart}
\documentclass[sigconf,nonacm]{acmart}
\usepackage{array,tabularx,balance,stfloats}
\usepackage{algorithm,algpseudocode}
\usepackage{subcaption,multirow}
\DeclareCaptionFont{enpanel}{\normalfont\fontsize{7.65}{8.8}\selectfont\color{black}}
\newcommand{\panellink}[2]{\mbox{\hyperref[fig:#1#2]{Figure~\ref*{fig:#1}(\subref*{fig:#1#2})}}}
\graphicspath{{figures/}}
\newcommand{\Fig}[2]{\mbox{\hyperref[fig:#1]{Figure~\ref*{fig:#1}#2}}}
\newcommand{\Tab}[1]{\mbox{\hyperref[tab:#1]{Table~\ref*{tab:#1}}}}
\newcommand{\Alg}[1]{\mbox{\hyperref[alg:#1]{Algorithm~\ref*{alg:#1}}}}
\newcommand{\Eq}[1]{\hyperref[eq:#1]{\mbox{Equation~(\ref*{eq:#1})}}}
\hypersetup{pdfstartview={FitH 792},pdfpagelayout=OneColumn}
\makeatletter
\def\@pdfview{xyz zoom 1650}
\makeatother
\newcommand{\eqmark}[1]{\raisebox{28pt}[0pt][0pt]{\hypertarget{eqtop.#1}{}}}
\renewcommand{\Eq}[1]{\hyperlink{eqtop.#1}{\mbox{Equation~(\ref*{eq:#1})}}}
\newcommand{\Sec}[1]{\mbox{\hyperref[sec:#1]{Section~\ref*{sec:#1}}}}
\newcommand{\Hkv}{H_{\mathrm{kv}}}
\newcommand{\QK}{\ensuremath{QK^{\top}}}
\newcommand{\wtP}{\widetilde P}
\newcommand{\wtO}{\widetilde O}
\newcommand{\spd}[1]{\ensuremath{#1\times}}
\newcommand{\tabstyle}{\fontsize{8.5}{10.2}\selectfont\setlength{\tabcolsep}{3pt}\renewcommand{\arraystretch}{1.16}}
\algrenewcommand\algorithmicrequire{\textbf{Input:}}
\algrenewcommand\algorithmicensure{\textbf{Output:}}
\algrenewcommand\algorithmicindent{1.00em}

\begin{document}
\lefthyphenmin=2\righthyphenmin=3
\hypersetup{hidelinks}
\setlength{\emergencystretch}{1.6em}
\setlength{\textfloatsep}{8pt plus 1.5pt minus 2pt}
\setlength{\dbltextfloatsep}{8pt plus 1.5pt minus 2pt}
\setlength{\floatsep}{10pt plus 1pt minus 1pt}
\setlength{\dblfloatsep}{12pt plus 2pt minus 2pt}
\renewcommand{\topfraction}{.93}
\renewcommand{\dbltopfraction}{.85}
\renewcommand{\textfraction}{.07}
\setcounter{dbltopnumber}{2}\setcounter{topnumber}{2}
\renewcommand{\floatpagefraction}{.86}
\renewcommand{\dblfloatpagefraction}{.82}
\clubpenalty=5000
\widowpenalty=10000
\displaywidowpenalty=10000

\title[CapsuleGQA]{CapsuleGQA: Group-Adaptive Attention Decoding \mbox{on Multi-HBM Arm SME Servers}}
\author{Chenyang Huang, Hang Cao, Hualun Zhu, Qinghua Yu, Yi He}
\affiliation{%
  \institution{Zhejiang University of Science and Technology}
  \city{Hangzhou}
  \country{China}
}
\renewcommand{\shortauthors}{Chenyang Huang et al.}
\hypersetup{pdfauthor={Chenyang Huang, Hang Cao, Hualun Zhu, Qinghua Yu, Yi He}}

\begin{abstract}
Grouped-query attention (GQA) decoding is the core computational stage of large language model (LLM) inference serving. Generating each token requires rescanning the growing key--value (KV) cache, placing high demands on memory bandwidth and matrix computation efficiency. Servers equipped with the Arm Scalable Matrix Extension (SME) and multiple high-bandwidth memory (HBM) domains combine high bandwidth with outer-product compute capability to accelerate decoding. However, existing implementations use fixed tile layouts that leave many SME tiles idle under narrow query groups. Whole-request scheduling also leaves many cores idle at low concurrency and causes load imbalance across HBM domains under variable request lengths. We propose CapsuleGQA, a GQA decoding framework for multi-HBM Arm SME servers that co-designs group-adaptive intra-core computation with multi-domain hierarchical scheduling. CapsuleGQA packs consecutive keys and values into KV capsules matched to both outer products. It adapts intra-core tile layouts and online softmax computation to query group width, reducing redundant outer products and separate transposes. At capsule granularity, a hierarchical scheduler then coordinates inter-domain data placement with intra-domain task assignment to preserve local HBM accesses and many-core load balance. On a 592-core Arm SME server with 16 HBM domains, CapsuleGQA achieves speedups of \spd{1.211} to \spd{18.249} over the current SOTA baseline across 20 GQA decoding workloads.
\end{abstract}


\maketitle
\hypersetup{hidelinks}
\raggedbottom
\setlength{\parskip}{0pt}
\setlength{\abovedisplayskip}{5pt plus 1.5pt minus 1.5pt}
\setlength{\belowdisplayskip}{5pt plus 1.5pt minus 1.5pt}

\section{Introduction}\label{sec:1}

Large language model (LLM) inference generates output one token at a time during autoregressive decoding. At long contexts, rescanning the growing historical key--value (KV) cache at every step becomes a major source of decoding latency. To compress cache footprint and memory traffic, mainstream models widely adopt grouped-query attention (GQA)~\cite{ainslie2023gqa}. In GQA, $G$ query heads in a group share one KV head so that multi-head matrix operations finish within a single KV scan. Many-core servers with multiple high-bandwidth memory (HBM) domains and the Arm Scalable Matrix Extension (SME)~\cite{xiu2024sme1,xiu2024sme2} combine high bandwidth with 2D outer-product compute. They provide a strong hardware foundation for accelerating GQA decoding.

\looseness=-1 However, existing implementations are constrained by both intra-core computation and multi-domain scheduling, preventing them from converting hardware bandwidth and outer-product throughput into sustained decoding speed. Within each core, mainstream models have only $G \in [4, 16]$ active query rows per KV head. A conventional $2\times2$ tile layout covers 32 rows, leaving at least half the ZA tiles idle on zero-padded rows and doubling BF16 outer-product instructions. Furthermore, \QK{} reduces along features whereas $PV$ reduces along keys, imposing orthogonal contiguous-pairing requirements on BF16 operands. Under a conventional row-major cache, scanning must repeatedly reorder keys and values online. Pre-blocking value features across the full sequence instead widens the address stride between adjacent feature blocks as sequence length grows. Online softmax weights also still require a separate transpose before the second outer product. Existing SME works do not eliminate both overheads simultaneously. SMEAtten and SMEPilot~\cite{zheng2026smeatten,chen2026smepilot} use a fixed $2\times2$ layout, issuing 1.94 times and twice the adapted outer-product lower bound for $G\le16$ even in native BF16. They also incur fine-grained block stack spills and cross-core pipeline packing overhead, respectively. The Arm Compute Library (ACL)~\cite{arm2025acl} adapts outer-product counts to the query row count. Even so, invoking matrix multiplication and SVE online softmax separately still packs weights per block and accesses intermediate buffers.

In multi-HBM-domain scheduling, domains share no last-level cache, so dispatching compute tasks across domains while keeping KV data in place triggers remote HBM accesses over the NUMA interconnect. Conversely, assigning one thread per whole request leaves many cores within each domain idle as concurrency drops. It also leaves most domains entirely idle when requests are fewer than HBM domains, while static mapping of variable-length requests easily concentrates long requests onto a few domains. Existing schedulers do not jointly resolve multi-domain locality and load balance. SMEAtten and SMEPilot assign whole heads or pipeline threads only within core clusters, neither sharding single heads across domains nor balancing variable-length loads online. Meanwhile, llama.cpp~\cite{ggml2025llamacpp} and OpenVINO~\cite{openvino2025cpuattn} target shared caches or uniform memory without coordinating HBM-domain placement. Cutting single-core instructions alone therefore cannot prevent variable-length imbalance or low-concurrency domain idleness; intra-core computation and multi-domain scheduling must be co-designed around a unified data layout.

To this end, we propose CapsuleGQA, a GQA decoding framework that connects group-adaptive intra-core computation with multi-domain hierarchical scheduling through page-aligned KV capsules. Within each core, KV capsules jointly organize local KV blocks upon insertion according to the reduction axes of both outer products, allowing both stages to stream at fixed intra-block offsets. When $G \le 16$, the microkernel reshapes the fixed ZA array to halve outer-product instructions. It also switches the online softmax vectorization axis alongside on-chip in-place weight pairing with group width, removing separate full-block weight transposes. Across HBM domains, the hierarchical scheduler C-Sched coordinates two decision levels at capsule granularity. When requests are at least the HBM domain count, it places whole requests online by cumulative key load for intra-domain merging. When requests are fewer than HBM domains, it shards requests contiguously across domains along capsule boundaries and transfers only compact partial states for two-stage merging. Within each domain, C-Sched switches between dynamic claiming and static partitioning by group width and per-core capsule supply, merging states deterministically in capsule start order.

We implement and evaluate CapsuleGQA on a 592-core Arm SME server with 16 HBM domains. Across 20 standard decoding workloads, CapsuleGQA achieves a \spd{4.754} geometric mean speedup over ACL alongside \spd{9.806} over SMEAtten and \spd{6.977} over SMEPilot. Our main contributions are summarized below:
\begin{itemize}
\setlength{\itemsep}{1.8pt}\setlength{\parsep}{0pt}
\item We propose a KV capsule layout matched to dual-outer-product operand requirements alongside a group-adaptive microkernel. Under a fixed ZA budget, the microkernel jointly adapts tile shape and online softmax vectorization with on-chip in-place weight pairing, reducing redundant outer products and separate transposes.
\item We propose C-Sched, a multi-HBM hierarchical scheduler that switches between online balanced placement and cross-domain contiguous sharding by concurrency and key load. Within each domain, it selects dynamic or static task assignment according to group width and block supply.
\item We evaluate CapsuleGQA on the Arm SME server through standard and real-model comparisons, single-core and whole-server ablations, plus parallel scaling alongside hardware and numerical analyses. Across 20 standard decoding workloads, CapsuleGQA achieves geometric mean speedups of \spd{4.754} to \spd{9.806} over baselines and reaches 81.3\% to 95.9\% whole-server effective HBM bandwidth utilization under full load.
\end{itemize}

\section{Background}\label{sec:2}

\subsection{GQA Decoding}\label{sec:2.1}

In autoregressive LLM decoding, conventional multi-head attention (MHA)~\cite{vaswani2017attention} maintains an independent KV cache for each query head, making per-step cache rereading a latency bottleneck at long contexts. Grouped-query attention (GQA)~\cite{ainslie2023gqa} lets multiple query heads share the same historical keys and values, compressing cache capacity and memory traffic while preserving generation quality. It is widely adopted by mainstream open-source models such as Qwen3~\cite{qwen2025qwen3} and Mistral~\cite{mistral2025small32}. GQA divides $H_q$ query heads evenly into $\Hkv$ groups so that each group of $G = H_q / \Hkv$ query heads shares one KV head. The special cases $G=1$ and $G=H_q$ degenerate into MHA and multi-query attention (MQA)~\cite{shazeer2019fast}, respectively. Given head dimension $D$ and history length $L$, single-step decoding for one KV head computes over current queries $Q \in \mathbb{R}^{G \times D}$ and historical keys and values $K, V \in \mathbb{R}^{L \times D}$:
\begin{equation}\label{eq:1}\eqmark{1}
S = \frac{\QK}{\sqrt{D}}, \quad P = \operatorname{softmax}(S), \quad O = PV .
\end{equation}

In mainstream GQA models, query group width $G$ is typically only 4 to 16, whereas long-context history length $L$ reaches thousands to tens of thousands. Each historical KV entry read via \Eq{1} is reused across only $G$ query rows in its group. The resulting low arithmetic intensity makes sustained decoding throughput primarily bound by main-memory bandwidth. To avoid explicitly writing back intermediate matrices $S$ and $P$ that grow linearly with $L$, decoding kernels scan in blocks along the key axis with online softmax~\cite{milakov2018online,dao2022flashattention}. By recursively updating row maxima $m$ alongside normalizers $\ell$ and unnormalized outputs $\wtO$, online softmax converges main-memory traffic to a single streaming read of historical $K$ and $V$.

Building on blockwise online softmax, batched GQA decoding exposes parallelism across three levels. Requests and KV heads execute independently without merging, yet task counts run short at low concurrency and assigning whole variable-length requests easily causes load imbalance. Within each KV block, the $G$ query heads in a group share matrix operations, so intra-core efficiency hinges on microkernel adaptation to $G$. When request- and head-level parallelism is insufficient, online softmax associativity~\cite{milakov2018online,rabe2021selfattention} allows one KV head to be split along key blocks into contiguous shards. Multiple cores or domains independently compute compact partial states $(m_r, \ell_r, \wtO_r)$ for rescaled merging, provided the underlying KV layout supports reordering-free scanning from any block boundary.

\subsection{SME Outer Products}\label{sec:2.2}

\begin{figure}[!t]
\centering\setlength{\parskip}{0pt}
\begin{subfigure}[t]{0.9900\linewidth}
  \centering
  \includegraphics[page=1,width=0.7800\linewidth]{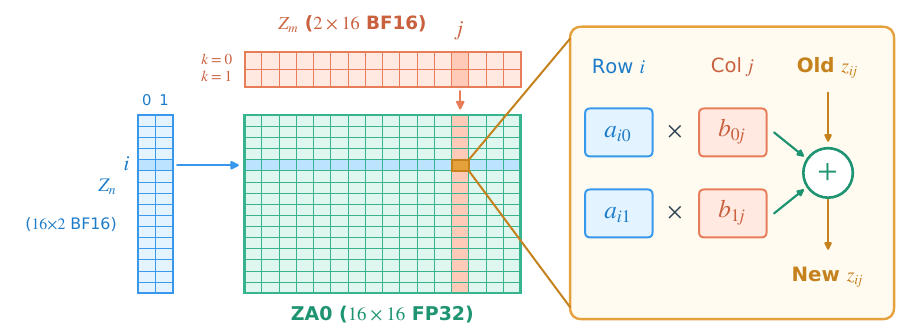}
  \caption{\texttt{BFMOPA} at 512-bit SVL}\label{fig:1a}
\end{subfigure}%
\par\nointerlineskip\vspace{3.0pt}
\begin{subfigure}[t]{0.9900\linewidth}
  \centering
  \includegraphics[page=2,width=0.7800\linewidth]{fig1_sme_microarch.pdf}
  \caption{Padding at $G=4$ and ZA row/column access}\label{fig:1b}
\end{subfigure}%
\par
\caption{Arm SME outer-product microarchitecture}\label{fig:1}
\Description{Arm SME outer-product microarchitecture}
\end{figure}

\begin{table}[b]
\caption{Arm SME platform hardware configuration}\label{tab:1}
\centering
\tabstyle\renewcommand{\arraystretch}{1.22}
\begin{tabular*}{\columnwidth}{@{\extracolsep{\fill}}ll@{}}
\toprule
Item & Configuration \\
\midrule
CPU & Armv9-A, 608 physical cores, 592 worker cores \\
Memory & 16 HBM domains; 37 worker, 1 OS core/domain \\
Cache & 32~KiB L1D per core, 768~KiB private L2 LLC \\
ISA & SME, SVE2, BF16, 512-bit SVL, 4~KiB ZA per core \\
\bottomrule
\end{tabular*}
\end{table}

To execute matrix multiply-accumulate across the $G$ query heads in a group within one KV scan, Arm SME~\cite{xiu2024sme1,xiu2024sme2,deng2026demystifying} introduces an on-chip 2D outer-product accumulator array ZA above streaming vectors. A single instruction accumulates the outer product of two vectors. \Tab{1} lists the hardware specifications of the Arm SME server. In streaming mode, a 512-bit streaming vector length (SVL) holds 16 FP32 or 32 BF16 lanes, and each core's 4~KiB ZA array provides four $16 \times 16$ FP32 tiles. As shown in \panellink{1}{a}, one BF16 outer-product instruction \texttt{BFMOPA} treats two 512-bit vectors as $16 \times 2$ and $2 \times 16$ micropanels. It accumulates two BF16 product pairs into each FP32 tile element in parallel. The four ZA tiles can be arranged flexibly, and each tile supports row-write and column-read slicing in \panellink{1}{b} to convert orientation inside the register array.

Applying conventional SME matrix kernels directly to GQA decoding, however, faces two intra-core mismatches. First, dual-outer-product pairing directions are orthogonal. \texttt{BFMOPA} requires adjacent reduction elements to sit contiguously in pairs, yet \QK{} reduces along features whereas $PV$ reduces along keys. Conventional row-major caches cannot satisfy both stages simultaneously, so online KV reordering and separate weight transposes add substantial non-outer-product overhead. Second, fixed layouts waste tiles at narrow group widths. Conventional GEMM arranges the four ZA tiles into a fixed $2\times2$ layout covering 32 output rows, whereas decoding has only $G$ active rows. As shown on the left of \panellink{1}{b}, active queries occupy only 12.5\% of rows at $G=4$. Whenever $G \le 16$, both lower ZA tiles spin entirely on zero-padded rows instead of expanding horizontally across columns, doubling outer-product instructions.

\begin{figure}[t]
\centering\setlength{\parskip}{0pt}
\begin{subfigure}[t]{0.9900\linewidth}
  \centering
  \includegraphics[page=1,width=0.8000\linewidth]{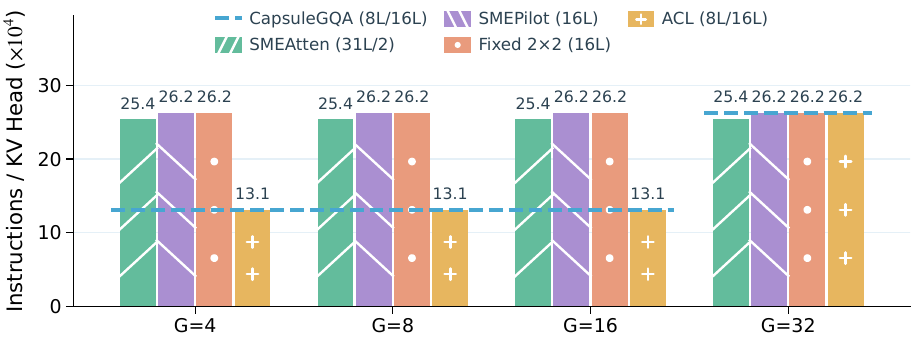}
  \caption{Derived outer-product instruction counts ($L=16{,}384$)}\label{fig:2a}
\end{subfigure}%
\par\nointerlineskip\vspace{3.0pt}
\begin{subfigure}[t]{0.9900\linewidth}
  \centering
  \includegraphics[page=2,width=0.8000\linewidth]{fig2_motivation_bottlenecks.pdf}
  \caption{Measured throughput ($G=8$, 592 cores)}\label{fig:2b}
\end{subfigure}%
\par
\caption{Two-level GQA decoding bottlenecks}\label{fig:2}
\Description{Two-level GQA decoding bottlenecks}
\end{figure}

\begin{table}[b]
\caption{Standard single-step decoding workload matrix}\label{tab:2}
\centering
\tabstyle\renewcommand{\arraystretch}{1.20}\fontsize{8.2}{10.0}\selectfont\setlength{\tabcolsep}{2pt}
\begin{tabular*}{\columnwidth}{@{\extracolsep{\fill}}lccc@{}}
\toprule
Group & $H_q$ & $\Hkv$ & $G = H_q / \Hkv$ \\
\midrule
G4 & 32 & 8 & 4 \\
G8 & 64 & 8 & 8 \\
G16 & 128 & 8 & 16 \\
G32 & 256 & 8 & 32 \\
\midrule
Mode & Concurrency $N$ & History Length $L$ & Workload Profile \\
\midrule
A & 592 & 16,384 & Equal-length, full load \\
B & 592 & 1,024--32,768 & Mooncake variable length \\
C64 & 64 & 16,384 & 4 requests per domain \\
C16 & 16 & 16,384 & 1 request per domain \\
C4 & 4 & 16,384 & Fewer requests than domains \\
\bottomrule
\end{tabular*}
\end{table}

\subsection{Decoding Bottlenecks}\label{sec:2.3}

Beyond single-core outer-product mismatches, long-context multi-request decoding relies on multi-HBM many-core architectures to surpass single-controller bandwidth limits. The Arm SME server in \Tab{1} comprises 16 HBM NUMA domains with 37 worker cores per domain connected directly to local HBM, but domains share no last-level cache. Reading remote KV entries across the NUMA interconnect severely degrades effective bandwidth, making local memory access hard to reconcile with inter-domain balance and low-concurrency parallelism. To diagnose bottlenecks at both levels, we fix $D=128$ and $\Hkv=8$ with conversation lengths from the Mooncake trace~\cite{qin2025mooncake}. This yields the 20 single-step workloads in \Tab{2}, which also serve as our benchmark suite in \Sec{4}.

\Fig{2}{} summarizes derived instruction counts and measured throughput across \Tab{2}. At the intra-core level, \panellink{2}{a} evaluates instruction counts at $L=16{,}384$ under native BF16 outer products. Fixed-$2\times2$ SMEAtten and SMEPilot constantly issue $15.5L$ and $16L$ \texttt{BFMOPA} instructions per KV head across all four group widths. SMEAtten computes the trailing 8 dimensions via vector dot products, while zero-padded tiles on G4--G16 keep both kernels at 1.94 times and twice the $8L$ adapted lower bound. ACL reduces outer products to the lower bound by row count, yet invoking matrix multiplication and SVE online softmax separately still incurs per-block packing and intermediate buffer traffic. At the multi-domain level at G8, \panellink{2}{b} shows request-parallel ACL falling from 31.3~TFLOPS on equal-length Mode A to 16.0~TFLOPS on variable-length Mode B due to domain imbalance. SMEAtten and SMEPilot drop similarly from 23.0 and 18.1~TFLOPS to 8.7 and 7.9~TFLOPS, respectively. As concurrency drops along C64 and C16 to C4, ACL falls to 0.31~TFLOPS while SMEAtten and SMEPilot retain only 0.17 and 0.30~TFLOPS. These results motivate co-designing a group-adaptive microkernel with multi-domain hierarchical scheduling around a unified blocked KV layout.

\begin{figure}[t]
\centering\setlength{\parskip}{0pt}
\includegraphics[width=0.9950\linewidth]{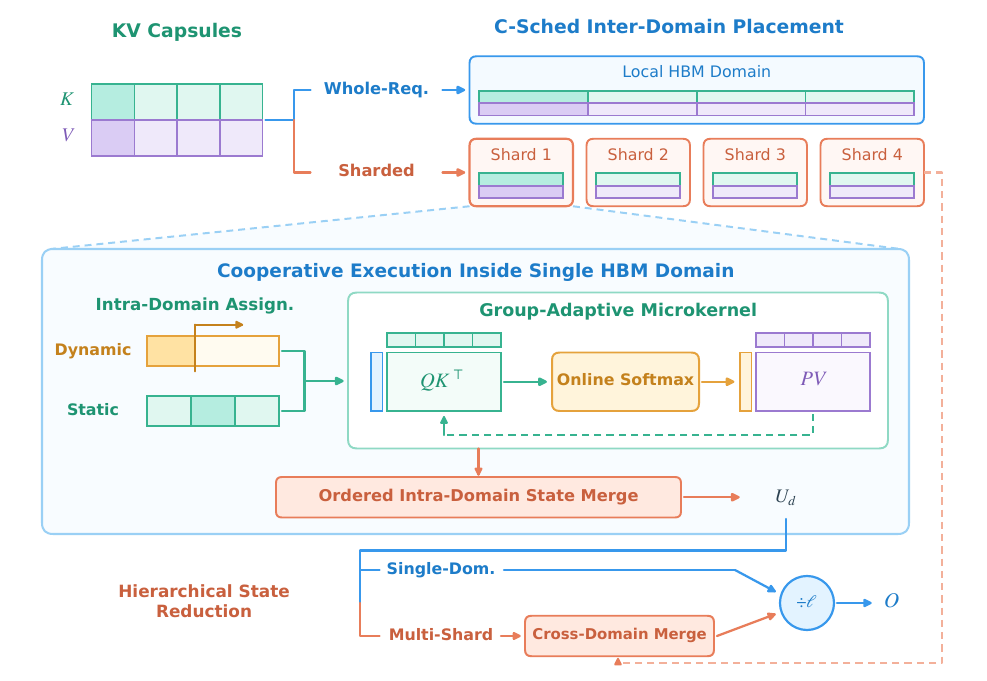}\par
\caption{CapsuleGQA execution framework}\label{fig:3}
\Description{CapsuleGQA execution framework}
\end{figure}

\section{CapsuleGQA Design}\label{sec:3}

\subsection{Execution Framework}\label{sec:3.1}

Targeting the two-level bottlenecks in \Sec{2.3}, \Fig{3}{} presents the execution framework of CapsuleGQA. The intra-core subsystem comprises KV capsules in \Sec{3.2} and the group-adaptive microkernel in \Sec{3.3}, whereas the multi-domain subsystem is coordinated by the hierarchical scheduler C-Sched in \Sec{3.4}. At the data layer, historical KV entries are pre-organized by fixed-length key blocks into KV capsules. Threads can scan independently from any capsule boundary, providing a unified substrate for streaming dual outer products and cross-core partitioning. Across HBM domains, C-Sched switches by request concurrency between online key-load-balanced whole-request placement and cross-domain contiguous sharding along capsule boundaries. Within each HBM domain, worker threads scan local capsules under dynamic or static policies and invoke the adaptive microkernel to fuse both outer products with online softmax. Thread partial states are then merged in order within each domain before either single-domain direct normalization or home-domain cross-shard reduction produces output $O$.

\subsection{KV Capsules}\label{sec:3.2}

KV capsules eliminate online KV reordering during scanning while aligning shard boundaries. Upon writing or appending historical KV entries, CapsuleGQA encapsulates fixed-length consecutive keys and values of one KV head into physically contiguous capsule blocks aligned with HBM page boundaries. Inside each capsule, the key region pairs adjacent features contiguously to match feature-axis reduction in \QK{}, allowing each query feature pair to be reused across consecutive keys within the block. The value region divides output features into fixed-length local panels. Within each panel, it interleaves the same feature of adjacent keys in pairs so one vector load feeds $PV$ outer products directly. Confining value panels inside individual capsules keeps the access stride between adjacent value panels constant rather than growing with total sequence length $L$, preserving cache locality and address translation efficiency. When a sequence's trailing capsule is partially filled, newly decoded tokens append in place at the next free position. CapsuleGQA allocates a fresh capsule only after the current block fills. Each capsule is self-contained and decoupled from query group width $G$. The same stored cache therefore feeds different microkernel tile layouts sequentially and lets any worker thread start scanning from a capsule boundary.

\subsection{Adaptive Microkernel}\label{sec:3.3}

\begin{algorithm}[t]
\caption{Group-adaptive SME microkernel}\label{alg:1}
\fontsize{8.35}{10.5}\selectfont\raggedright
\begin{algorithmic}[1]
\Require Scaled query block $Q$, local KV capsule $(K, V)$, group width $G$, current state $(m, \ell, \wtO)$
\Ensure Updated partial state $(m', \ell', \wtO')$
\State Set $(\tau, w) \gets (1\times4, 64)$ if $G \le 16$, else $(\tau, w) \gets (2\times2, 32)$
\State Scan $K$ in column blocks of width $w$ via layout $\tau$ to compute capsule scores $S \gets \mathrm{QK}_{\tau}(Q, K)$
\State $m' \gets \max(m, \operatorname{rowmax}(S))$, $\alpha \gets \exp(m - m')$
\If{$G < 16$}
  \State Vectorize $\wtP \gets \exp(S - m')$ along keys; pair BF16 weights $W$ in place via on-chip ZA slices
\Else
  \State Vectorize $\wtP \gets \exp(S - m')$ along query heads; narrow and pair BF16 weights $W$ directly
\EndIf
\State $\ell' \gets \alpha \odot \ell + \operatorname{rowsum}(\wtP)$, $\wtO' \gets \alpha \odot \wtO + \mathrm{PV}_{\tau}(W, V)$
\State \Return $(m', \ell', \wtO')$
\end{algorithmic}
\end{algorithm}

Built on the unified KV capsule format, the group-adaptive microkernel scans each local capsule under the fixed on-chip budget of four ZA tiles. \Alg{1} outlines this intra-core update: the microkernel adapts ZA arrangement $\tau$ and online softmax weight pairing to $G$, then executes $PV$ outer products to update the partial state. Both outer products and online softmax accumulate in FP32 throughout, narrowing probability weights to BF16 only right before $PV$.

For tile arrangement, at $G=32$ where active queries fill two tile rows, the microkernel uses a conventional $2\times2$ layout with per-pass column width $w=32$. When $G \le 16$, a single tile row already holds all active query rows. The microkernel unfolds the idle lower row horizontally into a $1\times4$ layout, doubling per-pass column coverage to $w=64$. Across \QK{} and $PV$, the four horizontal ZA tiles share one query feature vector or one key-pair weight vector. For $G \in \{4, 8, 16\}$, this halves \texttt{BFMOPA} instructions per KV head from $16L$ under a fixed layout to $8L$.

Between the two outer products, the online softmax vectorization axis and weight-packing path switch synchronously with $G$. Because a 512-bit vector holds 16 FP32 lanes, scores of a single key across query heads fill the vector when $G \ge 16$. The microkernel vectorizes online softmax along query heads, placing weights of adjacent keys for the same head in matching lanes so narrowing to BF16 pairs them directly. When $G < 16$, head-axis vectorization would leave at least half the lanes idle, so the microkernel switches to full-vector online softmax along keys for each active head. It then uses row-write and column-read slicing on the ZA array to reorient and interleave adjacent-key BF16 weights in place. This on-chip pairing avoids a standalone full-block probability transpose in memory across all group widths.

\subsection{Hierarchical Scheduling}\label{sec:3.4}

\begin{algorithm}[t]
\caption{C-Sched hierarchical decoding scheduler}\label{alg:2}
\fontsize{8.35}{10.5}\selectfont\raggedright
\begin{algorithmic}[1]
\Require $N$ requests $\{(Q_i, C_i, L_i)\}_{i=0}^{N-1}$, group width $G$, HBM domain count $D_{\mathrm{dom}}$
\Ensure Attention outputs $\{O_i\}_{i=0}^{N-1}$
\State $S \gets \max(1, \lfloor D_{\mathrm{dom}} / N \rfloor)$; initialize cumulative key load $a_d \gets 0$ for all $0 \le d < D_{\mathrm{dom}}$
\For{$i = 0, \ldots, N - 1$}
  \State If $N \ge D_{\mathrm{dom}}$, pick capacity-eligible domain $d_i$ with minimum $a_d$ and set $a_{d_i} \gets a_{d_i} + L_i$; else set $d_i \gets i S$
  \State Split capsule sequence $C_i$ evenly along capsule boundaries into $S$ shards across adjacent domains $d_i, \ldots, d_i + S - 1$
\EndFor
\State Select intra-domain policy $\pi$ between dynamic claiming and static partitioning from $G$ and per-core capsule supply
\For{\textbf{all} active domains $d$ in parallel}
  \State Intra-domain threads claim local capsule ranges under $\pi$ and invoke \Alg{1} for partial states
  \State Merge thread partial states in capsule start order into domain state $U_d$
\EndFor
\For{\textbf{all} $(i, h)$ on home domain $d_i$ in parallel}
  \State Merge $U_{d_i}[i, h], \ldots, U_{d_i + S - 1}[i, h]$ across domains if $S > 1$, then normalize to obtain $O_{i, h}$
\EndFor
\State \Return $\{O_i\}_{i=0}^{N-1}$
\end{algorithmic}
\end{algorithm}

Because the microkernel scans independently from any capsule boundary without reordering, C-Sched converts single-core throughput into aggregate bandwidth across multi-HBM domains without a shared last-level cache. \Alg{2} summarizes the workflow: C-Sched selects online balanced whole-request placement or cross-domain contiguous sharding by comparing active requests $N$ against HBM domain count $D_{\mathrm{dom}}$. It then coordinates intra-domain threads to invoke \Alg{1} in parallel over local capsules, followed by ordered local merging and home-domain normalization.

For inter-domain data placement, when $N \ge D_{\mathrm{dom}}$, C-Sched places each arriving whole request online onto a capacity-eligible HBM domain with the smallest cumulative resident key count $a_d$. This levels total scanned keys across domains under variable request lengths while enclosing local scanning alongside state merging and normalization entirely within local HBM with zero remote KV accesses. When $N < D_{\mathrm{dom}}$, whole-request placement would leave HBM domains idle, so C-Sched splits each request evenly along capsule boundaries into $S = \lfloor D_{\mathrm{dom}} / N \rfloor$ contiguous shards placed across adjacent HBM domains. Each shard domain scans local capsules in parallel and performs first-stage merging into a compact partial state $(m_r, \ell_r, \wtO_r)$ dependent only on $(G, D)$. Home domain $d_i$ then collects states from the remaining $S-1$ shard domains for second-stage cross-domain merging and normalization, trading minimal fixed-size state traffic for multi-domain HBM bandwidth aggregation.

For intra-domain task assignment and state reduction, C-Sched statically selects local multithreading policy $\pi$ from query group width $G$ and average per-core capsule supply without runtime hardware probing. At narrow group widths or abundant per-core capsule supply, short per-capsule runtime is sensitive to core timing jitter, so C-Sched uses domain-local dynamic claiming to balance tail latency. When group width is wide or per-core capsules are scarce, C-Sched switches to contiguous static partitioning to avoid atomic synchronization on a shared cursor. Under either policy, thread partial states are merged strictly in the start-position order of scanned capsules, ensuring deterministic and reproducible results across multithreaded and cross-domain execution.

\begin{figure*}[!t]
\centering\setlength{\parskip}{0pt}
\includegraphics[page=5,width=0.3550\linewidth]{fig7_main_compare.pdf}\par\nointerlineskip\vspace{1.6pt}
\begin{subfigure}[t]{0.2500\linewidth}
  \centering
  \includegraphics[page=1,height=85bp]{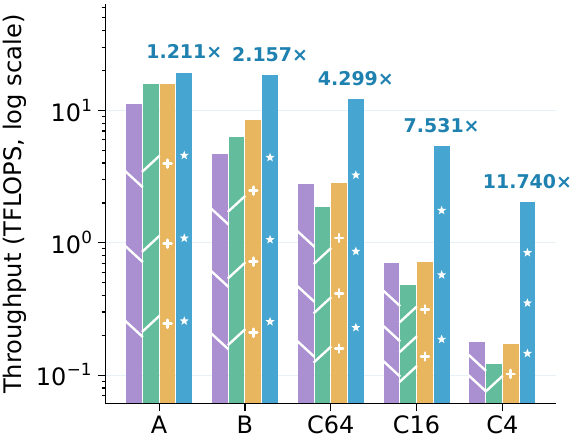}
  \caption{$G=4$}\label{fig:7a}
\end{subfigure}%
\hfill%
\begin{subfigure}[t]{0.2370\linewidth}
  \centering
  \includegraphics[page=2,height=85bp]{fig7_main_compare.pdf}
  \caption{$G=8$}\label{fig:7b}
\end{subfigure}%
\hfill%
\begin{subfigure}[t]{0.2500\linewidth}
  \centering
  \includegraphics[page=3,height=85bp]{fig7_main_compare.pdf}
  \caption{$G=16$}\label{fig:7c}
\end{subfigure}%
\hfill%
\begin{subfigure}[t]{0.2370\linewidth}
  \centering
  \includegraphics[page=4,height=85bp]{fig7_main_compare.pdf}
  \caption{$G=32$}\label{fig:7d}
\end{subfigure}%
\par
\caption{Standard workload decoding throughput}\label{fig:7}
\Description{Standard workload decoding throughput}
\end{figure*}

\begin{figure*}[!t]
\centering\setlength{\parskip}{0pt}
\includegraphics[page=5,width=0.3550\linewidth]{fig8_real_models.pdf}\par\nointerlineskip\vspace{1.6pt}
\begin{subfigure}[t]{0.2500\linewidth}
  \centering
  \includegraphics[page=1,height=85bp]{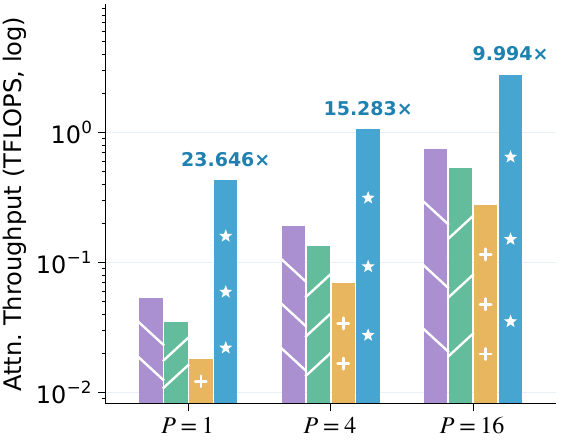}
  \caption{Dynamic attention ($L=1{,}024$)}\label{fig:8a}
\end{subfigure}%
\hfill%
\begin{subfigure}[t]{0.2370\linewidth}
  \centering
  \includegraphics[page=2,height=85bp]{fig8_real_models.pdf}
  \caption{Dynamic attention ($L=16{,}128$)}\label{fig:8b}
\end{subfigure}%
\hfill%
\begin{subfigure}[t]{0.2500\linewidth}
  \centering
  \includegraphics[page=3,height=85bp]{fig8_real_models.pdf}
  \caption{Whole-model decode ($L=1{,}024$)}\label{fig:8c}
\end{subfigure}%
\hfill%
\begin{subfigure}[t]{0.2370\linewidth}
  \centering
  \includegraphics[page=4,height=85bp]{fig8_real_models.pdf}
  \caption{Whole-model decode ($L=16{,}128$)}\label{fig:8d}
\end{subfigure}%
\par
\caption{Qwen3-30B-A3B dynamic decoding throughput}\label{fig:8}
\Description{48-layer dynamic attention throughput and whole-model steady-state decoding throughput of Qwen3-30B-A3B in llama.cpp at L=1,024 and L=16,128.}
\end{figure*}

\section{Evaluation}\label{sec:4}

\subsection{Experimental Setup}\label{sec:4.1}

\looseness=-1 We run whole-server experiments on the 16-domain, 592-core Arm SME server in \Tab{1}. The four group widths and five request modes in \Tab{2} form 20 standard workloads. On standard workloads, all three baselines prepack the KV cache outside the timing window into local HBM in BF16 and accumulate in FP32. ACL~\cite{arm2025acl} invokes its row-adapted BF16 SME matrix-multiplication microkernel and SVE~\cite{stephens2017sve} online softmax, placing requests across HBM domains via a predetermined static mapping with one thread per whole request. Neither SMEAtten~\cite{zheng2026smeatten} nor SMEPilot~\cite{chen2026smepilot} is open-source, and both papers use fixed-$2\times2$ FP32 outer-product microkernels. For an equal-precision comparison, we reproduce both core algorithms and upgrade their outer products to native BF16 \texttt{BFMOPA} instructions. SMEAtten originally targets full-sequence multi-head scaled dot-product attention (SDPA), interleaving outer products with SVE online softmax on the same core. For single-step GQA decoding, we stack the $G$ single-token queries sharing one KV head into a 32-row block and mask unused rows via predicates when $G < 32$. Following its task-allocation algorithm, threads divide whole requests evenly and claim any remainder during preparation, then process all KV heads within each assigned request sequentially during decoding. Per 32-row pass, this kernel executes $2\times2$ \texttt{BFMOPA} on the first 120 dimensions of \QK{} and on $PV$, while computing the last 8 dimensions via \texttt{BFDOT}. Fitting the BF16 query and key panels alongside the FP32 score panel in the $C_{\mathrm{L1}}=32~\mathrm{KiB}$ L1D cache requires $2(32D+Db)+4(32b)<C_{\mathrm{L1}}$, yielding $b<64$. We therefore select the largest power-of-two key block length, $b=32$. SMEPilot builds a staged matrix-and-vector pipeline, which we reproduce using native BF16 $2\times2$ \texttt{BFMOPA} and pairwise packing microkernels. It maps $G$ query heads into a 32-row block under ACL's static whole-request mapping. Within each domain, 24 SME matrix threads and 13 SVE online-softmax threads execute a double-buffered pipeline over 256-key blocks.

On standard workloads, performance comparisons alongside scaling and ablation experiments traverse the workload suite once in forward order and once in reverse. Each traversal measures every workload for two rounds with randomized method execution order~\cite{hoefler2015benchmarking}. Each round runs 10 timed iterations per method for performance and scaling experiments, or 50 for ablations. We take the median latency in each round and average the four medians to obtain execution time $T_{\mathrm{exec}}$ in seconds. Effective throughput is computed as $4H_qD\sum_i L_i/(10^{12}T_{\mathrm{exec}})$~TFLOPS, and cross-workload speedups use the geometric mean. Real-model multi-step decoding in \Sec{4.3} alongside hardware profiling in \Sec{4.6} and numerical verification in \Sec{4.7} follow their respective protocols.

\subsection{Decoding Performance}\label{sec:4.2}

\panellink{7}{a} through \panellink{7}{d} report whole-server throughput across the 20 standard single-step decoding workloads on a logarithmic y-axis, annotating CapsuleGQA's speedups over request-parallel ACL above the bars. CapsuleGQA achieves the highest throughput on all 20 workloads, with a \spd{4.754} geometric mean speedup over ACL alongside \spd{9.806} over SMEAtten and \spd{6.977} over SMEPilot.

\begin{figure*}[t]
\centering\setlength{\parskip}{0pt}
\includegraphics[page=3,width=0.3750\linewidth]{fig12_pmu_profile.pdf}\par\nointerlineskip\vspace{1.6pt}
\begin{subfigure}[t]{0.3450\linewidth}
  \centering
  \includegraphics[page=1,width=1.0000\linewidth]{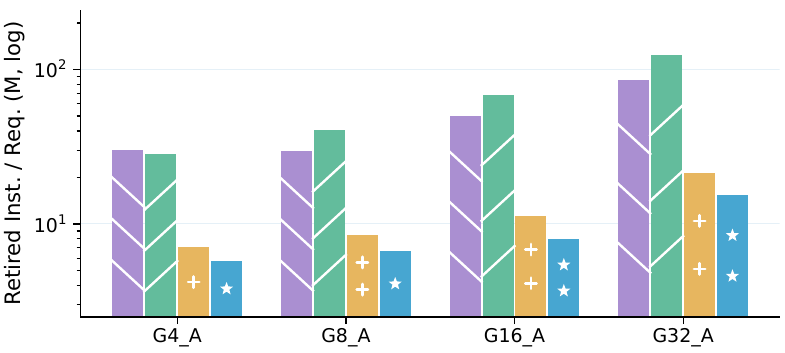}
  \caption{Retired instructions per request}\label{fig:12a}
\end{subfigure}%
\hspace{.017\linewidth}%
\begin{subfigure}[t]{0.3450\linewidth}
  \centering
  \includegraphics[page=2,width=1.0000\linewidth]{fig12_pmu_profile.pdf}
  \caption{L1D cache accesses per key}\label{fig:12b}
\end{subfigure}%
\par
\caption{Retired-instruction and L1D-access counts on Mode A}\label{fig:12}
\Description{Retired-instruction and L1D-access counts on Mode A}
\end{figure*}

\begingroup\emergencystretch=4em
On Mode A in \Tab{2} with 592 equal-length requests, CapsuleGQA achieves speedups of \spd{1.211} to \spd{1.410} over ACL. At the same group width, \Tab{5} in \Sec{4.6} shows that both methods issue identical BF16 outer-product instructions per KV head. \Fig{12}{} shows that CapsuleGQA retires fewer instructions per request and incurs fewer L1D accesses per key. As $G$ increases from 4 to 32, CapsuleGQA's throughput rises from 19.30 to 138.35~TFLOPS. We divide the logical KV bytes read per step by the execution time to obtain effective bandwidth. We then normalize this rate by the 5,032.7~GB/s aggregate bandwidth measured with a 592-core local HBM sequential streaming-read microbenchmark on the main-comparison node. Effective bandwidth utilization ranges from 85.9\% to 95.9\% on Mode A. On variable-length full-load Mode B, all three baselines drop sharply relative to Mode A due to inter-domain load imbalance under static mapping. CapsuleGQA balances domain loads online by cumulative keys through C-Sched, sustaining 81.3\% to 91.3\% effective HBM bandwidth utilization and widening speedups over ACL to \spd{2.157}--\spd{3.462}. At low concurrency with 64 to 4 requests, request-parallel ACL covers all 16 HBM domains on Modes C64 and C16. However, it runs only 4 or 1 thread per domain, leaving many intra-domain cores idle. On Mode C4, only 4 domains receive requests while the remaining 12 HBM domains stay entirely idle. CapsuleGQA utilizes local cores through intra-domain multithreaded scanning on Modes C64 and C16. On Mode C4, it splits each request contiguously across 4 adjacent domains to engage all 16 HBM domains. Speedups over ACL rise to \spd{4.299}--\spd{8.279} on Mode C64 and \spd{7.531}--\spd{14.990} on Mode C16. On Mode C4, speedups reach \spd{11.740}--\spd{18.249}, giving a \spd{9.080} geometric mean speedup across the three low-concurrency modes.\par\endgroup

Request-parallel ACL utilizes only 4 threads on Mode C4. To isolate parallel granularity effects, we keep ACL's matrix multiplication and online softmax kernels unchanged while refining its parallel unit to single KV heads. We distribute these heads round-robin across domain threads with local HBM prepacking, scaling Mode C4 to 32 threads without cross-thread merging. Compared with KV-head-parallel ACL, CapsuleGQA still leads on all 20 workloads with a \spd{1.772} geometric mean speedup. Thus, group-adaptive computation and capsule-level cross-domain sharding further improve performance beyond head-level parallelism.

\begin{figure*}[t]
\centering\setlength{\parskip}{0pt}
\begin{subfigure}[t]{0.2500\linewidth}
  \centering
  \includegraphics[page=1,height=100bp]{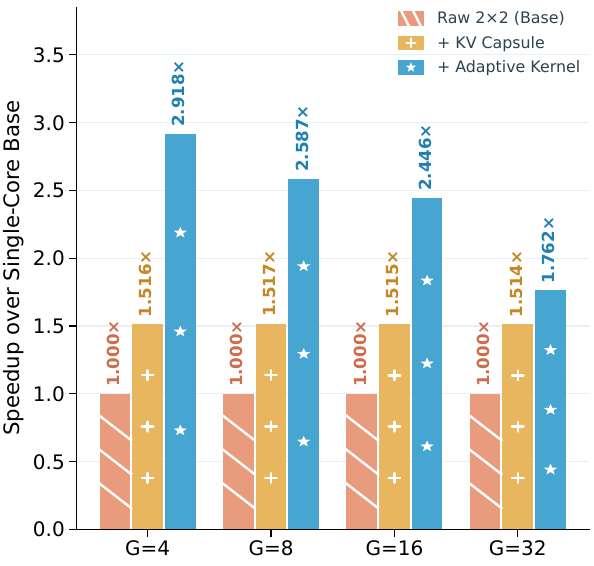}
  \caption{Single-core ablation ($L=16{,}384$)}\label{fig:9a}
\end{subfigure}%
\hspace{.017\linewidth}%
\begin{subfigure}[t]{0.6100\linewidth}
  \centering
  \includegraphics[page=2,height=100bp]{fig9_ablation.pdf}
  \caption{592-core server ablation}\label{fig:9b}
\end{subfigure}%
\par
\caption{Staged cumulative ablation speedups}\label{fig:9}
\Description{Staged cumulative ablation speedups}
\end{figure*}

\subsection{Real-Model Performance}\label{sec:4.3}

\looseness=-1 \Sec{4.2} evaluated single-step operator performance over prepacked static caches, whereas live inference appends KV entries token by token alongside projections and expert networks. We integrate all four implementations into llama.cpp~\cite{ggml2025llamacpp} revision \texttt{c35b667} to run the 48-layer Mixture-of-Experts model Qwen3-30B-A3B~\cite{qwen2025qwen3} on the Arm SME server with \texttt{Q4\_K\_M} weights and BF16 KV caches. Each layer has 32 query heads and 4 KV heads at $G=8$ and $D=128$. Across 6 workloads combining initial lengths $L\in\{1{,}024,16{,}128\}$ with concurrency $P\in\{1,4,16\}$, we decode 128 consecutive autoregressive steps across 256-key boundaries. Across four forward-and-reverse rounds, \panellink{8}{a} and \panellink{8}{b} report 48-layer dynamic attention throughput over steps 2--128, while \panellink{8}{c} and \panellink{8}{d} report whole-model steady-state decoding throughput. In all four panels, bar-top labels report CapsuleGQA's speedups over ACL.

\looseness=-1 For dynamic attention, CapsuleGQA achieves the highest throughput on all 6 workloads, delivering geometric mean speedups of \spd{18.301} over ACL alongside \spd{16.260} over SMEAtten and \spd{10.192} over SMEPilot. Comparing \panellink{8}{a} with \panellink{8}{b} reveals a baseline ranking reversal as context length grows. At $L=1{,}024$ with short histories, ACL is slowest because it repacks the entire 256-key tail block every step, whereas single-key in-place SMEAtten and dual-stage pipelined SMEPilot run faster. At $L=16{,}128$, history scanning dominates and 32-key SMEAtten becomes slowest due to frequent accumulator stack spills. Request-level assignment also restricts all three baselines to few cores and HBM domains when $P\le16$. CapsuleGQA appends each token in place within the open tail capsule without repacking and combines cross-domain sharding with intra-domain cooperative scanning via C-Sched. It accelerates dynamic attention over ACL by \spd{9.994}--\spd{23.646} at $L=1{,}024$ and \spd{12.336}--\spd{35.596} at $L=16{,}128$, while outperforming the fastest baseline SMEPilot by \spd{3.744}--\spd{8.086} and \spd{10.666}--\spd{32.476}, respectively.

\looseness=-1 How attention speedups translate to whole-model decoding depends on attention's share of per-step latency. At $L=1{,}024$ in \panellink{8}{c}, non-attention layers dominate, so whole-model steady-state decoding achieves \spd{1.078}--\spd{1.681} speedups over ACL. At $L=16{,}128$ in \panellink{8}{d}, 48-layer attention rises to 25.7\%--82.2\% of per-step latency across the three baselines, which CapsuleGQA reduces to 3.2\%--7.7\% without modifying non-attention operators. Whole-model steady-state decoding consequently speeds up by \spd{1.372}--\spd{3.675} over ACL alongside \spd{1.579}--\spd{5.273} over SMEAtten and \spd{1.319}--\spd{3.433} over SMEPilot. Under fixed-token replay at $L=16{,}128$ and $P=16$, CapsuleGQA's attention and whole-model speedups over ACL alongside SMEAtten and SMEPilot vary by under 1.3\%, ruling out generation-path divergence.

\subsection{Ablation Study}\label{sec:4.4}

To verify the benefits of our two intra-core designs and C-Sched separately, \panellink{9}{a} and \panellink{9}{b} present staged cumulative ablations on one core and on the 16-domain, 592-core server.

\looseness=-1 \panellink{9}{a} scans 8 KV heads of one request on a single thread at $L=16{,}384$. The single-core baseline uses row-major KV storage with a fixed $2\times2$ ZA layout, zero-padding query groups shorter than 32 rows and pairing features alongside reordering softmax weights online during scanning. Step 1 keeps the fixed $2\times2$ microkernel unchanged and introduces prepacked KV capsules alone. The fixed $2\times2$ microkernel zero-pads the remaining $32-G$ rows when $G<32$ and uses all 32 active query rows at $G=32$. It uniformly computes 32 rows and scans identical KV volume across all four group widths. Removing online KV pairing via prepacked capsules thus yields closely matched speedups of \spd{1.514} to \spd{1.517} over the row-major single-core baseline. Step 2 enables the group-adaptive microkernel on the same capsule layout. When $G \le 16$, the $1\times4$ layout halves the outer-product instruction count. The microkernel also adapts the online softmax vectorization axis and weight-packing path to group width, eliminating a separate full-block transpose. Relative to Step 1, Step 2 provides an additional speedup of \spd{1.164} to \spd{1.925} from $G=32$ to $G=4$, bringing cumulative speedups over the single-core row-major baseline to \spd{1.762}--\spd{2.918}.

\looseness=-1 \panellink{9}{b} reports cumulative speedups over the 592-core server baseline, which uses row-major KV storage with a fixed $2\times2$ ZA layout and statically binds each request to one thread. Step 1 enables KV capsules and the group-adaptive microkernel while keeping this assignment, delivering speedups of \spd{1.461} to \spd{2.858}. Step 2 adds C-Sched, raising the total speedup to \spd{1.663}--\spd{27.599}. This whole-server ablation runs on another node, where effective bandwidth utilization for the baseline and both steps is referenced to that node's measured 5,066.0~GB/s sustained HBM streaming-read bandwidth.

\looseness=-1 On Mode A, C-Sched uses guided dynamic claiming for $G \le 16$ and static partitioning for $G=32$. Across all four group widths, the full implementation achieves \spd{1.663}--\spd{1.849} speedups over the server baseline. Effective HBM bandwidth utilization rises from 52.1\%--52.4\% on the server baseline to 76.5\%--85.6\% in Step 1, and reaches 86.6\%--96.9\% after adding C-Sched. On Mode B, placing requests by cumulative key count balances domain loads. Speedups reach \spd{4.152}--\spd{4.637}, and effective HBM bandwidth utilization rises from 34.5\%--46.2\% in Step 1 to 82.6\%--92.5\% in Step 2. On Modes C64 through C4, C-Sched distributes scans across threads within each domain and shards requests across domains when needed. All 16 HBM domains participate, yielding \spd{10.201}--\spd{27.599} speedups over the server baseline. On Mode C64, effective HBM bandwidth utilization rises from 10.4\%--17.0\% in Step 1 to 60.8\%--67.7\% in Step 2.

\begin{figure}[!t]
\centering\setlength{\parskip}{0pt}
\includegraphics[page=3,width=0.8900\linewidth]{fig10_domain_scaling.pdf}\par\nointerlineskip\vspace{2.1pt}
\begin{subfigure}[t]{0.5300\linewidth}
  \centering
  \includegraphics[page=1,height=77bp]{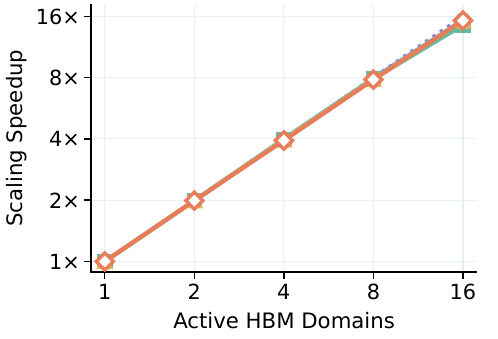}
  \caption{Cross-domain weak scaling \mbox{(37 req/domain)}}\label{fig:10a}
\end{subfigure}%
\hfill%
\begin{subfigure}[t]{0.4500\linewidth}
  \centering
  \includegraphics[page=2,height=77bp]{fig10_domain_scaling.pdf}
  \caption{Cross-domain strong scaling \mbox{(32 total requests)}}\label{fig:10b}
\end{subfigure}%
\par
\caption{Cross-domain parallel scaling speedups}\label{fig:10}
\Description{Cross-domain weak and strong scaling on log2-log2 axes from 1 to 16 active HBM domains.}
\end{figure}

\begin{figure}[!t]
\centering\setlength{\parskip}{0pt}
\includegraphics[page=3,width=0.8900\linewidth]{fig11_thread_scaling.pdf}\par\nointerlineskip\vspace{2.1pt}
\begin{subfigure}[t]{0.5300\linewidth}
  \centering
  \includegraphics[page=1,height=77bp]{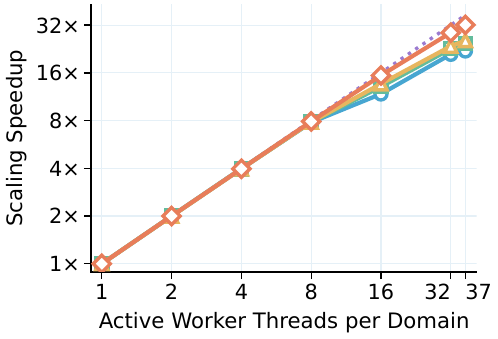}
  \caption{Intra-domain scaling \mbox{(full-load Mode A)}}\label{fig:11a}
\end{subfigure}%
\hfill%
\begin{subfigure}[t]{0.4500\linewidth}
  \centering
  \includegraphics[page=2,height=77bp]{fig11_thread_scaling.pdf}
  \caption{Intra-domain scaling \mbox{(low-concurrency Mode C16)}}\label{fig:11b}
\end{subfigure}%
\par
\caption{Intra-domain thread scaling speedups}\label{fig:11}
\Description{Intra-domain thread scaling on Mode A and Mode C16 on log2-log2 axes from 1 to 37 active worker threads per domain.}
\end{figure}

\begin{table*}[!b]
\caption{Outer-product instruction counts and cycles per key on Mode A}\label{tab:5}
\centering
\tabstyle\renewcommand{\arraystretch}{1.09}
\begin{tabular*}{\textwidth}{@{\extracolsep{\fill}}llrlr@{}}
\toprule
$G$ & Method & Outer-Product Ops & Formula & Cycles \\
\midrule
4 & CapsuleGQA $1\times4$ & 131,072 \texttt{BFMOPA} & $8L$ & 90.8 \\
8 & CapsuleGQA $1\times4$ & 131,072 \texttt{BFMOPA} & $8L$ & 91.7 \\
16 & CapsuleGQA $1\times4$ & 131,072 \texttt{BFMOPA} & $8L$ & 92.3 \\
32 & CapsuleGQA $2\times2$ & 262,144 \texttt{BFMOPA} & $16L$ & 103.4 \\
\midrule
4--16 & ACL & 131,072 \texttt{BFMOPA} & $8L$ & 90.4--101.8 \\
32 & ACL & 262,144 \texttt{BFMOPA} & $16L$ & 146.1 \\
4--32 & SMEAtten & 253,952 \texttt{BFMOPA} & $15.5L$ & 113.8--426.1 \\
4--32 & SMEPilot & 262,144 \texttt{BFMOPA} & $16L$ & 140.5--481.7 \\
\bottomrule
\end{tabular*}
\par\vspace{3pt}\noindent\parbox{\textwidth}{\footnotesize Note: Outer-product instruction counts are reported per KV head from loop bounds and disassembly. Cycles denotes the 592-core average cycles per key per KV head, summing the 24 matrix and 13 vector threads per domain for SMEPilot. Native-BF16 SMEAtten uses $b=32$, issuing $4\times60\times(L/32)=7.5L$ \texttt{BFMOPA} on the first 120 \QK{} dimensions plus $0.25GL$ \texttt{BFDOT} on the last 8, alongside $8L$ \texttt{BFMOPA} on $PV$.}
\end{table*}

\subsection{Parallel Scaling}\label{sec:4.5}

\looseness=-1 We evaluate cross-HBM-domain scaling in \Fig{10}{} and intra-domain thread scaling in \Fig{11}{} at $L=16{,}384$ across all four group widths. Both figures define scaling speedup as current throughput over the starting-point throughput of the same curve. For cross-HBM-domain scaling, \Fig{10}{} fixes 37 worker threads per domain and scales active HBM domains by powers of two from 1 to 16. Weak scaling in \panellink{10}{a} fixes 37 requests per domain, so each domain scans and merges within local HBM without cross-domain KV transfers. At 16 domains, speedups reach \spd{14.475} to \spd{15.313} with 90.5\% to 95.7\% parallel efficiency. Strong scaling in \panellink{10}{b} fixes total requests at $N=32$, reaching 16-domain speedups of \spd{6.844} to \spd{8.543} with 42.8\% to 53.4\% parallel efficiency. At $G=16$, speedups at 4 and 8 domains are \spd{3.733} and \spd{3.725}, remaining nearly flat. Each domain processes whole requests independently, so single-step latency is set by the last domain to finish. Scaling from 4 to 8 domains halves requests per domain from 8 to 4 and shortens the median domain completion time by about 0.79~ms. However, the slowest domain's lag behind this median also grows by about 0.79~ms, nearly offsetting the scaling gain. At 16 domains with 2 requests per domain, assignable capsules per thread fall by half and trigger C-Sched to switch from guided dynamic claiming to static partitioning. The slowest domain's lag shrinks from 0.82~ms at 8 domains to 0.17~ms, reducing step latency to 0.865~ms and reaching a \spd{8.056} speedup.

\looseness=-1 For intra-domain thread scaling, \Fig{11}{} keeps all 16 domains active. Each domain reserves 1 of its 38 physical cores for the operating system and scales worker threads from 1 to 37. Under full-load Mode A in \panellink{11}{a}, all four group widths scale nearly linearly within 8 threads to \spd{7.796}--\spd{7.902}. At 37 threads, lower-arithmetic-intensity $G \in \{4, 8, 16\}$ approach the single-domain HBM read-bandwidth ceiling at \spd{21.990}--\spd{25.571}, whereas $G=32$ with higher compute density per access rises to \spd{32.149}. On low-concurrency Mode C16 in \panellink{11}{b}, each domain processes 1 request. Speedups for $G=4$ and $G=8$ peak at 16 threads at \spd{8.599} and \spd{9.320}, whereas $G=16$ and $G=32$ continue rising to 32-thread peaks of \spd{10.413} and \spd{12.925}. For $G=4$ and $G=8$, per-capsule compute is small, so C-Sched retains guided dynamic claiming. Raising threads per domain from 16 to 32 and 37 halves and further reduces the average capsules scanned per thread. Meanwhile, scan segments and partial states to merge per domain rise from 111 to 176 and 194. This added task-claiming and state-merging work lowers 37-thread speedups to \spd{6.031} and \spd{6.335}, respectively. Beyond 16 threads, $G=16$ switches to static partitioning as per-core capsule supply shrinks. Together with always-static $G=32$, it lets each of the 32 threads scan a complete range within a single KV head. At 37 threads, ranges crossing KV-head boundaries raise partial states per domain from 32 to 44. Threads in the intra-domain barrier also rise from 32 to 37 while 8 threads still perform per-head merging. The extra synchronization and merging work may offset part of the scan savings, lowering speedups to \spd{9.871} and \spd{12.018}, respectively.

\subsection{Hardware Profiling}\label{sec:4.6}

We derive outer-product instruction counts from loop bounds and disassembly, and measure hardware events for a single request on one core as well as Mode A on 592 cores. In each traversal, we collect three event groups separately. For each group, we discard one warm-up iteration and take the median of five samples. We average the two traversal medians for each event. \Tab{5} reports outer-product instructions per KV head and average 592-core cycles per key on Mode A across methods. \panellink{12}{a} and \panellink{12}{b} further compare retired instructions per request and L1D cache accesses per key across group widths.

\looseness=-1 On a single core, raising $G$ from 4 to 32 increases CapsuleGQA's retired instructions per key from 43.5 to 114.1 and L1D accesses from 11.8 to 24.6. Meanwhile, L2 refills hold steady at 8.05 to 8.08, close to the eight 64-byte cache lines for 512 bytes of KV data per key. This matches query-head reuse of the shared KV cache within each group. On 592-core Mode A, \Tab{5} shows that CapsuleGQA issues $8L$ BF16 outer-product instructions per KV head for $G \in \{4, 8, 16\}$, with 90.8 to 92.3 average cycles per key. At $G=32$, outer-product instructions double to $16L$, whereas average cycles per key rise by only 12.0\% over $G=16$ to 103.4. Combined with 118.0 retired instructions per key on this workload, CapsuleGQA retires 1.14 instructions per cycle.

CapsuleGQA and ACL execute identical BF16 outer-product counts at each group width, yet CapsuleGQA cuts control and memory access overhead through its capsule layout and transpose-free weight packing. In \panellink{12}{a} and \panellink{12}{b}, CapsuleGQA reduces retired instructions per request by 18.0\%--29.0\% and L1D accesses per key by 29.3\%--45.6\% over ACL across all four group widths. At $G=32$, cycles per key in \Tab{5} drop from 146.1 to 103.4, a 29.2\% reduction. For native-BF16 SMEAtten and SMEPilot, fixed $2\times2$ layouts still keep \texttt{BFMOPA} counts at 1.94 times and twice CapsuleGQA for $G\le16$, plus trailing-8-dimension \texttt{BFDOT} in SMEAtten. Combined with 32-key stack-spill reordering and cross-core pipeline packing, they retire 4.90--8.62 and 4.40--6.27 times CapsuleGQA's instructions per request, respectively. Their per-key cycles consequently reach 113.8--426.1 and 140.5--481.7, matching the throughput gaps in \Sec{4.2}.

\subsection{Numerical Verification}\label{sec:4.7}

We test the numerical accuracy of mixed-precision outer products and the fast vector exponential approximation across all four group widths and four sequence lengths from 1,024 to 65,536. At $L=16{,}384$, we also cover five input distributions: normal and flat-uniform alongside spiky plus positive- and negative-shifted extremes. Checking each output element $y$ against FP64 reference $r$ under $|y - r| \le 10^{-3} + 10^{-2}|r|$ yields a 100\% pass rate across all elements when using identical BF16 inputs. With original FP32 reference inputs that include quantization error, the pass rate stays at 100\% on the three regular distributions and reaches 98.61\%--98.62\% on the two extreme shifts. To verify repeatability under dynamic scheduling at $G=4$, we repeat the same single-step decode 10 times with fixed inputs. We test both Mode A with intra-domain merging and Mode C4 extended to $L=65{,}536$ with cross-domain merging. The merge order fixed by capsule start positions preserves consistency despite varying capsule-claiming traces across runs. In both settings, the maximum absolute difference between the 9 subsequent runs and the first run is zero.

\section{Related Work}\label{sec:5}

\subsection{KV Layouts}\label{sec:5.1}

\looseness=-1 One class of KV cache optimizations improves decoding efficiency by shrinking memory read volume. Representative approaches include multi-head KV sharing in GQA~\cite{ainslie2023gqa} and cross-request shared-prefix reuse in SGLang~\cite{zheng2024sglang} alongside Hydragen~\cite{juravsky2024hydragen} and RelayAttention~\cite{zhu2024relayattention}. Other methods adopt paged management in PagedAttention~\cite{kwon2023pagedattention} and vAttention~\cite{prabhu2025vattention} or low-bit quantization in KIVI~\cite{liu2024kivi} and KVQuant~\cite{hooper2024kvquant}. Dynamic salient-token selection is further explored in SparQ~\cite{ribar2024sparq} and Quest~\cite{tang2024quest}. For dense physical layouts, SolidAttention~\cite{zheng2026solidattention} interleaves keys and values by token to enlarge solid-state drive transfer granularity. Meanwhile, vLLM's CPU AMX backend~\cite{vllm2025cpuamx} pairs keys by feature and interleaves values by token. By contrast, CapsuleGQA encapsulates paired key blocks and locally interleaved value panels into page-aligned, self-contained capsules matched to both outer products. This fixes the local value-panel stride while aligning directly with cross-domain shard boundaries.

\subsection{Microkernel Design}\label{sec:5.2}

\looseness=-1 Building on online softmax~\cite{milakov2018online}, FlashAttention~\cite{dao2022flashattention} along with FLAT~\cite{kao2023flat} and FuseMax~\cite{nayak2024fusemax} cut off-chip memory traffic via intra-tile operator fusion. FlashAttention-3~\cite{shah2024flashattention3} uses register permutations to match probability layouts, and its open-source implementation~\cite{dao2024flashattention_src} merges query heads by group width. On CPUs, GotoBLAS~\cite{goto2008anatomy} and BLIS~\cite{vanzee2015blis} prepack panels in microkernel traversal order, while LibShalom~\cite{yang2021libshalom} and HelloSME~\cite{remke2024hellosme} optimize narrow Arm GEMM and SME outer-product throughput. MeAtten~\cite{fu2024meatten} and SMEPilot~\cite{chen2026smepilot} adopt fused NEON kernels and heterogeneous cluster pipelines, respectively. SMEAtten~\cite{zheng2026smeatten} explores $1\times4$ and $2\times2$ layouts during prefill, and vLLM's AMX backend~\cite{vllm2025cpuamx} switches microkernels at 16 query rows, yet Intel AMX supports only whole-tile transfers. CapsuleGQA instead exploits bidirectional row-and-column slicing in Arm SME ZA to co-design decoding ZA tile reshaping with online softmax vectorization axes and on-chip in-place weight packing.

\subsection{Parallel Scheduling}\label{sec:5.3}

\looseness=-1 For GPU decoding, FlashAttention-2~\cite{dao2024flashattention2} along with Flash-Decoding~\cite{dao2023flashdecoding} and FlashDecoding++~\cite{hong2024flashdecodingpp} partition and merge work along query or key dimensions. LeanAttention~\cite{sanovar2024leanattention} and FlashInfer~\cite{ye2025flashinfer} dynamically balance variable-length loads. In distributed systems, Ring Attention~\cite{liu2024ringattention} and Tree Attention~\cite{shyam2024treeattention} organize ring KV passing and tree reductions, respectively. On multi-core CPUs, SMEAtten~\cite{zheng2026smeatten} assigns whole attention heads by cluster compute capacity. Meanwhile, llama.cpp~\cite{ggml2025llamacpp} splits single requests along sequences and OpenVINO~\cite{openvino2025cpuattn} toggles dynamic and static loop schedules for shared L3 caches. Prior NUMA studies~\cite{majo2012numa,reguly2023xeonmax,ibeid2025aurora} and TileKV~\cite{tilekv2026} focus on thread affinity alongside page placement and shared-prefix pairing. For multi-HBM architectures without a shared last-level cache, C-Sched co-designs inter-domain placement with intra-domain capsule-level dynamic-static scheduling, preserving local HBM accesses alongside low-concurrency scaling and variable-length load balance.

\section{Conclusion}\label{sec:6}

\looseness=-1 We presented CapsuleGQA, a GQA decoding framework for multi-HBM Arm SME servers that connects a group-adaptive SME microkernel with C-Sched multi-domain hierarchical scheduling through dual-outer-product-aligned KV capsules. For $G \le 16$, CapsuleGQA halves the BF16 outer-product instruction count relative to a fixed $2\times2$ layout and eliminates separate full-block weight transposes. Across varying concurrency and sequence lengths, C-Sched preserves local HBM accesses and many-core load balance. On 20 standard decoding workloads across a 16-domain, 592-core Arm SME server, CapsuleGQA achieves a \spd{4.754} geometric mean speedup over request-parallel ACL alongside \spd{9.806} over SMEAtten and \spd{6.977} over SMEPilot. At low concurrency, its geometric mean speedup over ACL rises to \spd{9.080}. It still achieves a \spd{1.772} geometric mean speedup over KV-head-parallel ACL and sustains 90.5\% to 95.7\% weak scaling efficiency across 16 domains. When integrated into llama.cpp running Qwen3-30B-A3B, CapsuleGQA accelerates 48-layer dynamic attention by geometric means of \spd{18.301} over ACL alongside \spd{16.260} over SMEAtten and \spd{10.192} over SMEPilot. Future work will explore combining KV capsules with low-bit quantization and sparse token selection to support efficient inference at longer contexts.

\balance
\bibliographystyle{ACM-Reference-Format}
\setlength{\bibsep}{2.20pt plus 2.5pt minus 1.5pt}
\renewcommand{\bibfont}{\fontsize{8.0}{9.15}\selectfont\setlength{\baselineskip}{9.15pt plus .35pt minus .25pt}\interlinepenalty=10000}
\Urlmuskip=0mu plus 1mu\relax
\bibliography{references}
\end{document}